\documentclass[journal]{IEEEtran}

\usepackage{amsmath,amsfonts}
\usepackage{array}
\usepackage[caption=false,font=normalsize,labelfont=sf,textfont=sf]{subfig}
\usepackage{textcomp}
\usepackage{stfloats}
\usepackage{url}
\usepackage{verbatim}
\usepackage{graphicx}
\usepackage{cite}
\usepackage{booktabs}
\usepackage{xcolor}
\usepackage[hidelinks]{hyperref}

\newcommand{\sysname}{ConfAuto}
\newcommand{\papertitle}{\sysname{}: Securing GUI Agent Interaction on Untrusted Mobile Hosts}
\newcommand{\paperkeywords}{mobile GUI agents, Android, confidential computing, Arm CCA, GPU, PCIe}

\hypersetup{
    pdftitle={\papertitle},
    pdfauthor={Bo Yang, Jingzhou Zhu, Yuheng Jin, Ji Zhang, Rong Fan, Fengyuan Xu, Sheng Zhong},
    pdfkeywords={\paperkeywords}
}

\begin{document}
\bstctlcite{IEEE:BSTcontrol}

\title{\papertitle}

\author{Bo~Yang,
    Jingzhou~Zhu,
    Yuheng~Jin,
    Ji~Zhang,
    Rong~Fan,
    Fengyuan~Xu,~\IEEEmembership{Member,~IEEE,}
    and~Sheng~Zhong,~\IEEEmembership{Fellow,~IEEE}%
    \thanks{Bo~Yang, Jingzhou~Zhu, Yuheng~Jin, Fengyuan~Xu, and Sheng~Zhong are with the State Key Laboratory of Novel Software Technology, Nanjing University, Nanjing 210023, China (e-mail: bo.yang@smail.nju.edu.cn; jingzhou.zhu@smail.nju.edu.cn; 522025330172@smail.nju.edu.cn; fengyuan.xu@nju.edu.cn; zhongsheng@nju.edu.cn).}%
    \thanks{Ji~Zhang and Rong~Fan are with Meituan (e-mail: zhangji14@meituan.com; fanrong\_1992@163.com).}%
    \thanks{Fengyuan~Xu is the corresponding author.}}

\maketitle

\begin{abstract}
    Mobile GUI agents automate existing applications, but a compromised host can silently inspect or manipulate the interaction on which GUI automation depends.
We present \sysname{}, a system that protects full mobile GUI interaction with unmodified applications while enabling users to review and correct execution throughout automation.
\sysname{} enforces a protection boundary built on Arm CCA Realms and derived from application dependencies and direct user interaction, covering the complete Android GUI environment and its exclusively assigned devices.
The assigned GPU drives the display and accelerates protected on-device AI inference while applications remain visible and interactive during automation.
However, assigning devices exclusively is not sufficient on a shared PCIe hierarchy, where configuration updates can still violate isolation across devices.
We preserve this isolation in trusted firmware by validating how each update affects other devices and atomically committing accepted updates.
Complex device management remains in the untrusted host, keeping the trusted computing base for this enforcement small.
Our security analysis establishes the confidentiality and integrity of application state and GUI interaction against a compromised host and malicious Realms.
We implement a QEMU prototype for security validation and a Raspberry Pi 5 prototype to evaluate end-to-end functionality and performance.
Experiments show that \sysname{} enforces device isolation, preserves compatibility with unmodified applications, and incurs modest runtime overhead.
Through enterprise workflow case studies, we demonstrate that \sysname{} enables end-to-end GUI automation using existing graphical interfaces and backends.

\end{abstract}


\section{Introduction}

\begin{figure}[t]
    \centering
    \includegraphics[width=\linewidth]{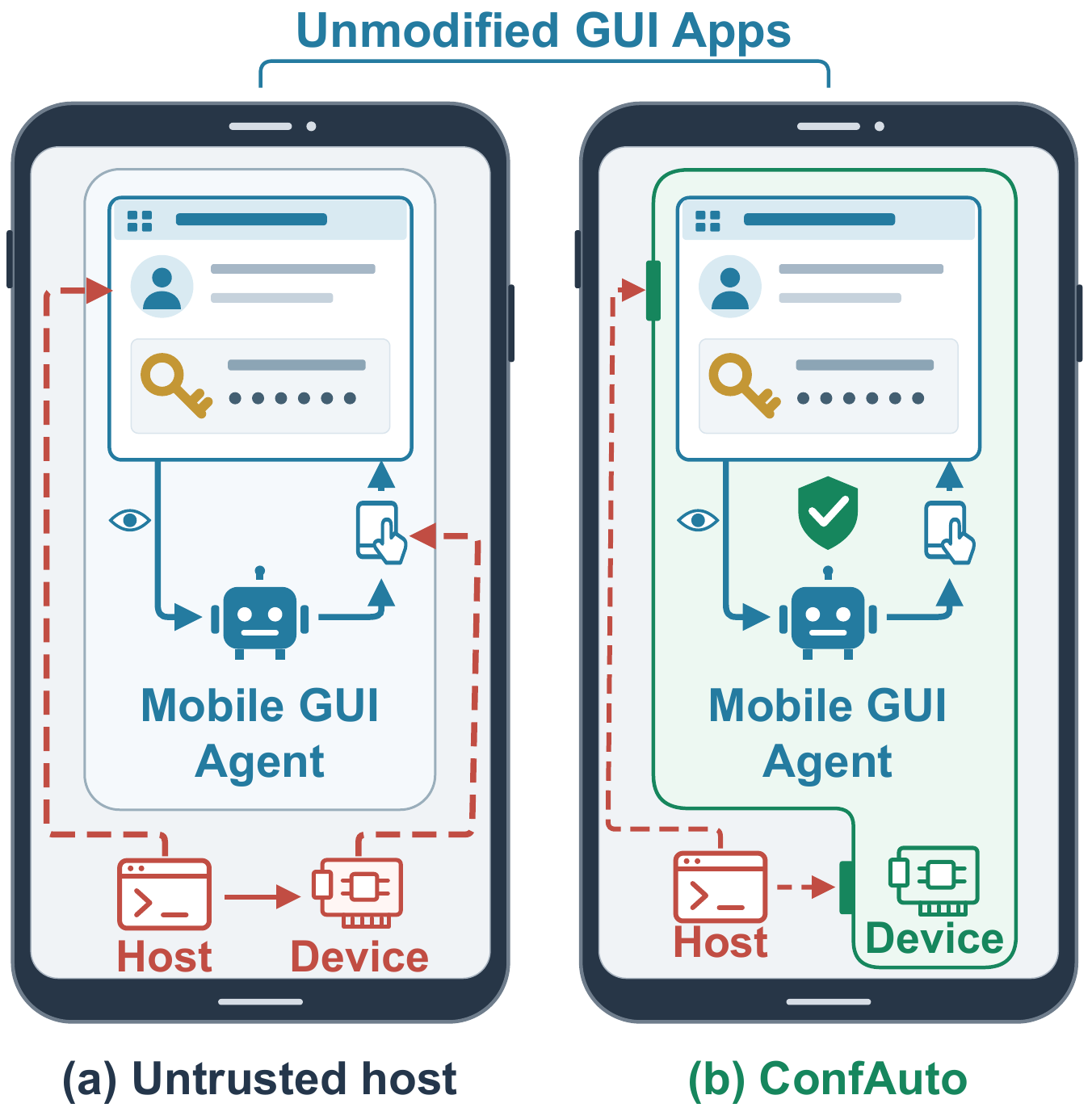}
    \caption{Mobile GUI automation using the same unmodified application under an untrusted host.
        (a) The complete GUI interaction is exposed to attacks.
        (b) \sysname{} protects the complete Android GUI environment for the application and agent, together with its assigned devices, blocking host attacks on both.}
    \label{fig:scenario}
\end{figure}

Consider an employee who asks a mobile GUI agent to send temporary access credentials through an enterprise application.
The agent completes this task directly through the existing graphical interface, requiring no custom programming interfaces or source code changes~\cite{android2026computercontrol, zhao2026aohp}.
The employee needs a way to watch the agent work and step in using the same interface.
However, when such automation runs on a personal mobile device outside enterprise administration~\cite{BYOD_security_issues}, the underlying host operating system (OS) and hypervisor cannot be trusted.
As shown in Figure~\ref{fig:scenario}(a), a compromised host can exploit its privileged control to silently inspect sensitive application state or manipulate what the agent and user observe and what their actions accomplish~\cite{Cloak_and_Dagger, HOT_MOBILE_ROOTKIT}.

Existing confidential agent systems protect agent execution or command authorization~\cite{abdollahi2026agentee, lu2026hostabuse}, while privacy defenses for mobile GUI agents limit what remote models learn~\cite{shen2026caped, hu2026privauto}.
Recent work on confidential computing for Android isolates selected workloads while the main Android environment remains under host control~\cite{kuhne2026aster}.
These protections do not cover the complete GUI environment supporting automated execution and user interaction.
We therefore define our security goal as preserving the confidentiality and integrity of complete mobile GUI interaction.

Unmodified mobile applications rely on different sets of system services outside their own processes to execute and present their interfaces.
A required service under host control can expose or alter the application state it processes.
Reconstructing these dependencies behind a narrow protected interface requires costly application-specific knowledge and adaptation.
To preserve compatibility across unmodified applications, we derive a software protection boundary covering them together with the complete Android GUI environment.

Complete protection also depends on the display and input devices that present application state and receive user actions.
We extend the protection boundary to these integrated SoC and PCIe peripherals so that the protected environment communicates directly with the user without host mediation.
To realize this boundary, we build on Arm Confidential Compute Architecture (CCA), which isolates virtual machines (VMs) in the Realm world, called Realms, from the Normal world and supports remote attestation~\cite{ArmLearnArchitectureCCA, ArmSpecRME}.
To attach these peripherals directly, we rely on prior CCA designs supporting exclusive assignment~\cite{sang2025portal, sridhara2024acai}.

However, we identify an isolation gap in prior exclusive PCIe assignment designs, where configuration updates can still violate isolation across devices on a shared hierarchy.
A requester may be authorized to configure its own device even when the update affects access to another device~\cite{pcie-spec, pcie-acs-spec}.
For example, the host can configure an address decoding range on its own device to overlap that of an assigned graphics processing unit (GPU), intercepting sensitive data destined for that GPU~\cite{Zhou/SP.2012.42}.
On PCIe controllers that use a shared selector to choose the target device, a competing operation can also redirect a configuration update to an assigned device after its target has been checked.
Maintaining the full protection boundary therefore requires preserving exclusive access to assigned devices while the host and other Realms continue operating their peripherals.

We present \sysname{} (Figure~\ref{fig:scenario}(b)), a system that protects the confidentiality and integrity of complete mobile GUI interaction against a compromised host and malicious Realms.
\sysname{} runs unmodified applications and a local GUI agent within a Realm containing the complete Android GUI environment, protecting application state together with its supporting system services.
Exclusively assigned devices connect this environment directly to the user, with the GPU driving the display and accelerating protected on-device AI inference such as local speech recognition.
Applications remain visible and interactive throughout both recognition and automation.
Model inference for the agent can run either locally within the Realm or on a trusted server over a secure channel.

\sysname{} prevents operations by one owner from undermining the isolation established for another owner's assigned devices.
Hardware access restrictions force host and Realm configuration requests through \sysname{}'s PCIe Configuration Commit Engine in the Realm Management Monitor (RMM), which verifies that they preserve isolation across devices before issuing physical updates.
The engine validates and submits each accepted transaction atomically, preventing concurrent requests from redirecting it or invalidating its isolation checks.
For assigned devices, guest drivers retain standard configuration operations through a restricted view that preserves the isolation of other devices.
Complex device management remains in the untrusted host, keeping the trusted computing base (TCB) for this enforcement small.

We implement \sysname{} on QEMU for security validation and on a Raspberry Pi 5 to evaluate end-to-end functionality and performance.
Our security analysis establishes the confidentiality and integrity of the protected interaction, and validation experiments confirm the underlying CCA and PCIe isolation mechanisms.
All 64 unmodified Android applications pass compatibility testing.
Lifecycle measurements show that our PCIe design adds no mediation overhead during application execution and GUI automation.
Relative to running directly on the host, \sysname{} adds 12.2\% to average application cold-start latency, 0.05\% to graphics frame time, and 5.0\% (CPU) or 0.8\% (GPU) to on-device AI inference latency.
We also demonstrate end-to-end GUI automation with on-device speech recognition on the physical prototype.
In enterprise workflow case studies, we demonstrate that protected GUI automation in \sysname{} completes sensitive tasks 3.38$\times$ to 12.77$\times$ faster than manual execution on successful runs.

Our contributions are as follows.
\begin{itemize}
    \item We present \sysname{}, a system that protects the confidentiality and integrity of complete mobile GUI interaction.
          We derive its protection boundary from the service dependencies of unmodified applications, covering the full Android environment and extending to display and input devices for direct user interaction.

    \item We design an interactive, GPU-enabled Android execution environment inside a Realm, eliminating Normal world service mediation from the GUI automation loop.
          \sysname{} keeps applications visible and directly interactive throughout automation while the assigned GPU both drives the display and accelerates on-device AI inference.

    \item We show that existing secure device assignment is insufficient for shared PCIe hierarchies, where configuration updates can violate cross-device isolation.
          We design a PCIe Configuration Commit Engine that mediates every configuration request and admits only updates preserving isolation across devices.

    \item We implement and evaluate \sysname{} on QEMU and Raspberry Pi 5 prototypes.
          Our security analysis and validation show that \sysname{} protects confidentiality and integrity while enforcing device isolation.
          Evaluations demonstrate that \sysname{} preserves compatibility with unmodified Android applications at modest runtime overhead and automates enterprise workflows without changes to existing backends.
\end{itemize}

This paper extends our conference work~\cite{yang2026closing}, accepted at the 22nd International Conference on Mobility, Sensing and Networking.
That work derived and realized the protection boundary for complete mobile GUI interaction, using exclusively assigned devices for direct user interaction and GPU acceleration.
In this journal extension, we design the PCIe Configuration Commit Engine to preserve isolation across devices on shared PCIe hierarchies while keeping the enforcement TCB small (Section~\ref{sec:design-pcie}).
We implement the engine in \sysname{} (Section~\ref{sec:impl-commit-engine}) and extend our security analysis and experiments to evaluate PCIe device isolation (Sections~\ref{sec:security-pcie} and~\ref{sec:eval-pcie}).
Our results confirm that \sysname{} preserves exclusive access to assigned devices alongside active host peripherals, without adding mediation overhead during application execution (Section~\ref{sec:eval-config-cost}).

\section{System and Threat Model}

\subsection{System Setting}

We consider a GUI agent that operates an existing, unmodified Android application on a mobile device with an untrusted privileged host.
The local agent observes the application's graphical interface and submits actions through the GUI environment.
The resulting application state supplies the next observation.
The user supplies a task request for automation and can review and correct execution through the same interface.
Model inference can run either locally or on a trusted server, while the target application continues to use its existing backend services and transport protection.

\sysname{} runs unmodified applications and the agent within an Arm CCA Realm containing the full Android GUI environment and exclusively assigns the required integrated or PCIe peripherals to that Realm.
Local processing of task requests, including speech recognition, runs within the Realm.
For remote inference, the local agent exchanges task data with the trusted server over an authenticated secure channel.
The host schedules Realms and manages unassigned devices.

\subsection{Security Goals}

During an active session, \sysname{} must preserve the confidentiality and integrity of application runtime state and GUI interaction against a compromised Normal world host and malicious Realms.
Each observation must authentically reflect the current target application state, and each action must remain authentic and intact until executed.
Display output and user input must likewise be protected from adversary inspection and manipulation.
For remote inference, the trusted server must authenticate the Realm's software state and authorized agent session, and \sysname{} must authenticate the server.

\sysname{} must preserve the isolation of its assigned devices against interference from the host or other Realms.
Throughout a PCIe device's assignment, its physical memory-mapped I/O (MMIO) windows must not overlap the active decoding ranges of other endpoint devices.
The routing and address translation controls required to isolate that device must also remain intact.

\subsection{Threat Model and Assumptions}
\label{sec:threat-model}

The adversary controls Normal world software, including the host OS and hypervisor, and can launch malicious Realm VMs.
It can attempt to read or modify application code and runtime state through privileged memory and device access, or manipulate GUI interaction, for example by capturing screen contents or injecting GUI actions.
The adversary can operate its own devices and issue crafted PCIe configuration requests, for example to make a device's decoding range overlap an assigned MMIO window or to let device traffic bypass System Memory Management Unit (SMMU) checks.
It can also attempt to alter shared PCIe controller state to redirect configuration updates or device transactions.

We trust the platform processor, memory and I/O isolation hardware, integrated and PCIe peripherals, and Arm CCA firmware, and assume that device transaction identities cannot be forged.
We also trust the approved software running within the protected Realm and the software on its assigned devices.
We rely on existing mechanisms for exclusive device assignment in CCA~\cite{sridhara2024acai,sang2025portal}, including interrupt isolation~\cite{bertschi2027devloredeviceinterruptprotection}.
For remote inference, we rely on a trusted server and a secure channel to protect messages between the authenticated endpoints against disclosure, modification, and replay.

We assume a static PCIe topology and exclude hot-plug and re-enumeration attacks.
The threat model excludes persistent data at rest, denial of service, side channels, physical attacks, sharing an assigned device among multiple owners, and intentional misuse by authorized users.
The correctness of model decisions and hardware mechanisms enabling users to verify that the protected Realm controls the physical display and input devices are also out of scope.

\section{System Design}

\begin{figure*}[t]
    \centering
    \includegraphics[width=\linewidth]{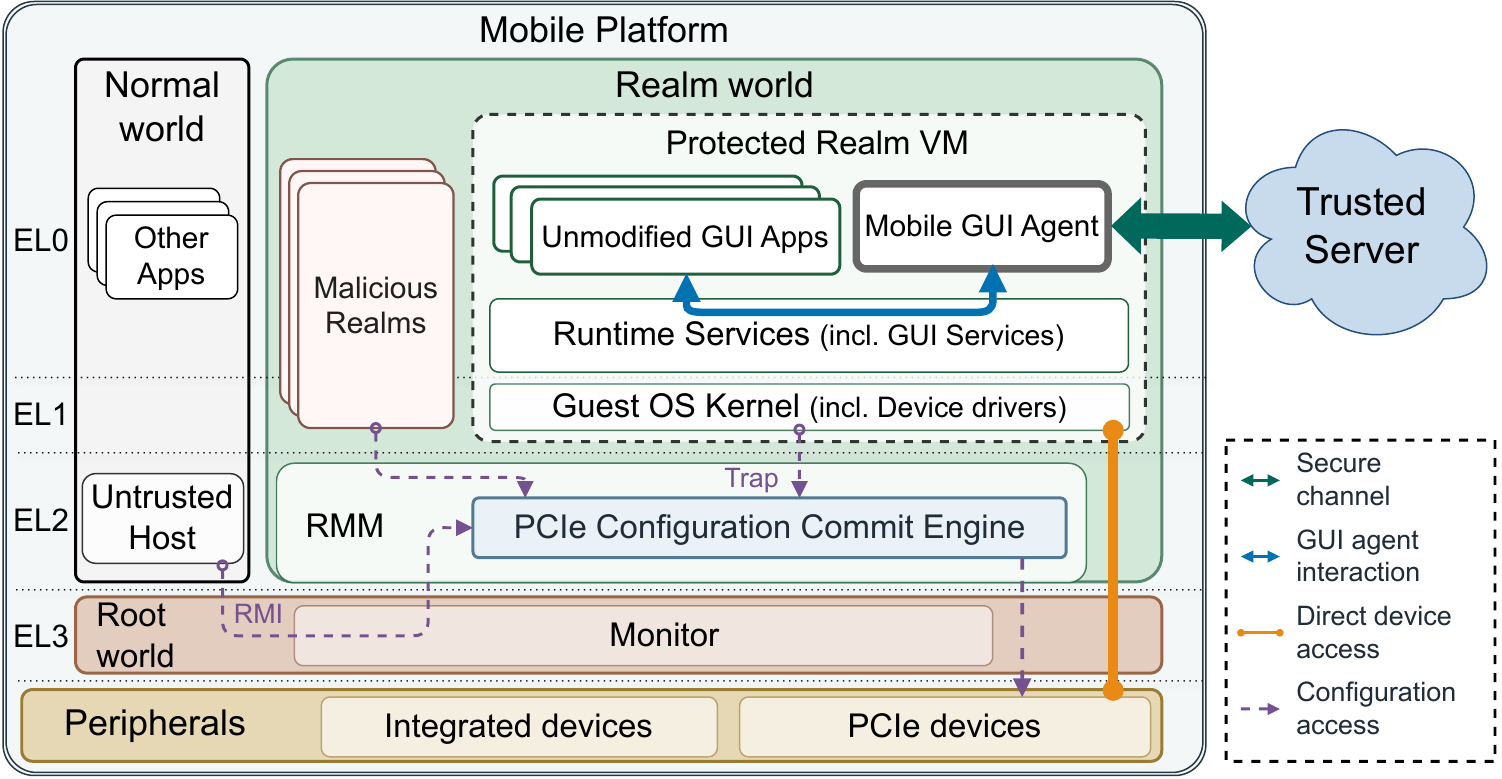}
    \caption{Architecture of \sysname{}.
        The Realm runs unmodified applications and the local agent in the complete Android GUI environment.
        It accesses assigned devices directly and uses a secure channel to the trusted server.
        The RMM's commit engine mediates host and trapped guest PCIe configuration accesses.
    }
    \label{fig:v3-architecture}
\end{figure*}

As shown in Figure~\ref{fig:v3-architecture}, \sysname{} keeps the application state used by the agent within the protected environment that presents it to the user.
A Realm runs unmodified applications and the local agent within the complete Android GUI environment, using exclusively assigned devices for direct physical interaction.
The RMM protects Realm execution, and \sysname{} extends it to enforce isolation across devices on shared PCIe hierarchies.
For remote inference, an authenticated secure channel connects the local agent to the trusted server.
The local protection boundary remains the same whether inference runs locally inside the Realm or on a trusted server.

\subsection{Protected GUI Execution}

Unmodified Android applications depend on services outside their own processes to execute and interact through the GUI\@.
Both observation generation and action execution rely on these services, and different applications invoke different combinations of them.
For example, an email application displaying temporary credentials depends on system graphics services to compose the displayed interface and provide screen content for capture.
If these services remain under host control, the host can read the sensitive content or alter the interface seen by the agent and user.
To preserve compatibility without reconstructing a different set of Android services for each application, we protect the application and the complete Android GUI environment together inside \sysname{}'s Realm.
The local GUI agent runs within the same boundary because it obtains observations and submits actions through these services.
Arm CCA's Granule Protection Check (GPC) protects the Realm's code and runtime data from access by the Normal world.
Applications retain their standard installation and execution lifecycle and use their existing backends without code or interface changes.

\subsubsection{Attestation and session establishment}

To establish trust before task execution, the Realm starts with an initial measurement covering the guest kernel, the immutable Android root image, and packages bundled in that image.
The local GUI agent and target application are either included in this measured payload or verified and admitted at runtime under a provisioning policy anchored in the measured Android image.

For remote inference, \sysname{} establishes an attested Transport Layer Security (TLS) session bound to fresh CCA attestation evidence~\cite{weinhold2025separate}.
The trusted server verifies platform authenticity and checks the initial Realm measurement against expected values, while \sysname{} authenticates the server.
The local agent then presents a credential over this channel, such as a token entered by the user, to authorize the agent session.

\subsubsection{Observation and action loop}

Android renders the target application's live interface within the Realm, where the local agent captures each observation through Android runtime services.
The reasoning model combines task context with the current observation to generate a structured GUI action specifying an operation and its parameters.
When inference runs locally, observations and generated actions stay within the Realm.
For remote inference, the local agent sends the task request and observations to the trusted server, which gathers the required task information and prepares the context used by the reasoning model.
Over the secure channel, the server returns actions whose parameters carry any sensitive information needed by the target application.
The local agent interprets each action within the Realm and submits it to Android framework services.
Android applies the operation to the unmodified application, whose updated interface state supplies the next observation.
This loop continues until the model returns a terminal status.

\subsection{Protected User Interaction}

We extend protection to display and input devices, preventing the host from inspecting or altering the displayed content and user input.
\sysname{} presents the application's live interface directly through its assigned GPU, and its assigned input controller delivers user input to drivers within the Realm.
The application environment that supplies agent observations also produces the rendered interface presented to the user.
Users retain direct interaction with the application during automation and can review intermediate and final states.
They can correct the visible outcome through the application's interface or a further task instruction to the local agent.

The assigned GPU also accelerates on-device AI inference within this environment.
For spoken requests, the Realm runs speech recognition on this GPU, converting audio to text without exposing either representation to the Normal world.
The local agent passes the recognized instruction to the reasoning model locally or over the secure channel to the trusted server.
The application remains visible and interactive during speech recognition and subsequent automation.

\subsection{Exclusive Device Access and Isolation}

Protected GUI execution and direct user interaction require exclusive access to the devices serving the Realm.
\sysname{} maintains this access while the host and other Realms operate their own peripherals.
\sysname{} builds on existing CCA mechanisms for protected access to integrated devices~\cite{wang2024cage,sang2025portal} and PCIe devices~\cite{sridhara2024acai}.
Assigned MMIO windows reside in the Realm physical address space (PAS), and the RMM permits Stage-2 mappings to each window only for its owning Realm.
The GPC and RMM Stage-2 mappings restrict CPU access, while trusted SMMU configuration confines direct memory access (DMA) to authorized memory.

On a shared PCIe hierarchy, configuration operations on one device can alter the address decoding or routing on which another device's exclusive access depends.
\sysname{}'s PCIe Configuration Commit Engine in the RMM mediates and validates every configuration access from the host and Realms to preserve isolation across devices (Section~\ref{sec:design-pcie}).
The GPC and Stage-2 mappings isolate the physical configuration interface, so only the engine can issue transactions through it.
Drivers within the Realm access the assigned MMIO windows directly through the established Stage-2 mappings, without mediation by the engine.

\section{PCIe Configuration Commit Engine}
\label{sec:design-pcie}

\begin{figure*}[t]
    \centering
    \includegraphics[width=\textwidth]{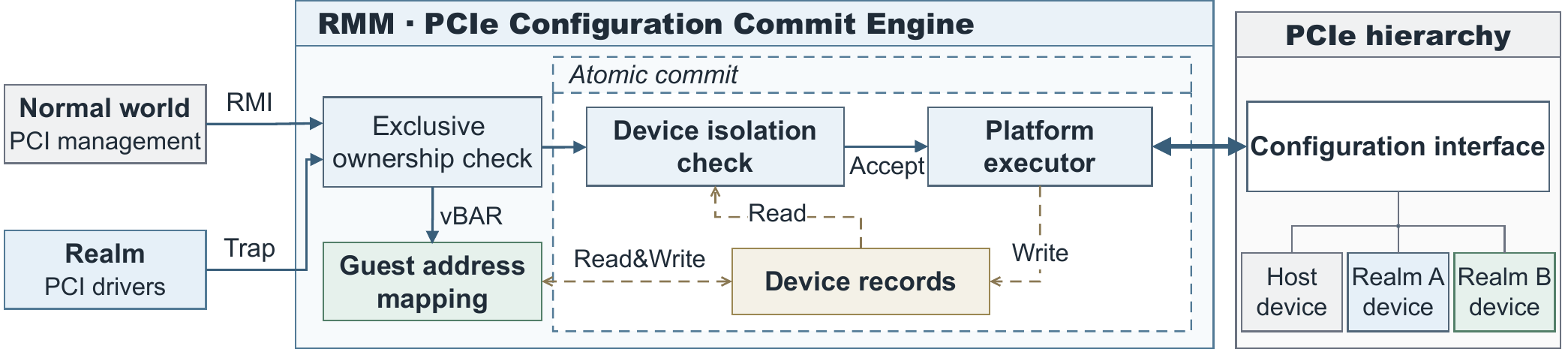}
    \caption{PCIe Configuration Commit Engine in \sysname{}.
        For endpoint requests, the engine first checks device ownership.
        Guest address changes update virtual mappings, while physical accesses that pass the isolation check reach the configuration interface through the platform executor.
    }
    \label{fig:pcie-commit-engine}
\end{figure*}

Existing device assignment designs restrict direct access to individual PCIe devices, yet configuration updates can still violate isolation across devices on a shared hierarchy.
For example, the compromised host can program an unassigned device's base address register (BAR) so that the decoded range overlaps an assigned device's MMIO window, without accessing the victim's registers~\cite{Zhou/SP.2012.42}.
\sysname{} introduces the PCIe Configuration Commit Engine in the RMM to preserve isolation across devices.
As illustrated in Figure~\ref{fig:pcie-commit-engine}, the engine checks ownership for endpoint requests and validates physical configuration updates before commit, maintaining disjoint MMIO decoding and intact forwarding and translation controls throughout each assignment.
Because enforcement operates through standard PCIe configuration interfaces, \sysname{} supports conventional PCIe hardware without requiring specialized device extensions.

\subsection{Controlling Configuration Submission}

\sysname{} separates the final validation and submission of PCIe configuration transactions from complex device management.
The untrusted host retains management logic such as enumeration and resource allocation, keeping the TCB for PCIe enforcement small.
The engine validates each physical configuration request against device isolation requirements and issues accepted transactions through a minimal platform executor.

Arm CCA hardware access controls enforce this division of authority because \sysname{} delegates physical PCIe configuration spaces and relevant controller registers to Realm PAS under exclusive RMM control.
The GPC blocks direct Normal world accesses to these physical regions, while RMM Stage-2 tables exclude them from Realm CPU mappings and SMMU Stage-2 tables exclude them from device DMA mappings.
Host configuration requests therefore enter through the Realm Management Interface (RMI), while guest accesses to an emulated configuration interface trap into the engine through Stage-2 translation aborts.
The engine enforces ownership checks that reject host accesses to assigned devices and confine Realm requests to devices owned by the caller.

\subsection{Enforcing Isolation Across Devices}

Across every physical configuration update, each assigned CPU physical MMIO window must remain backed exclusively by its assigned device, and device transactions must remain subject to the required SMMU checks.
The engine checks proposed updates against its trusted device records, which track ownership and resource allocations across the hierarchy, including endpoint BAR ranges and upstream bridge windows.
Because physical BARs specify PCIe bus addresses~\cite{pcie-spec} while Stage-2 mappings operate on CPU physical addresses, our isolation check accounts for host bridge translation when relating endpoint decoding to the CPU physical MMIO windows assigned to a Realm.
At assignment, the engine verifies exclusive ownership and disjoint endpoint decoding before updating the device's record with its owning Realm and physical MMIO windows.

The engine retains this record throughout the assignment, even when the owning driver temporarily disables memory decoding.
It continues to block other devices from activating overlapping ranges, preserving exclusive access when the driver enables decoding again.

The engine validates the decoding state produced by configuration updates before that state takes effect.
A 64-bit BAR update can expose intermediate addresses across partial writes, while a staged address becomes effective when memory decoding is enabled~\cite{pcie-spec}.
With decoding active, the engine rejects a BAR write if any part of the resulting range overlaps another device's assigned MMIO window.
With decoding disabled, it tracks staged BAR values and blocks any conflicting window when decoding is enabled.

To keep SMMU isolation effective across the hierarchy, \sysname{} also protects required forwarding and address translation controls.
Before assigning any device, the engine configures Access Control Services (ACS)~\cite{pcie-acs-spec} to redirect peer transactions upstream for SMMU checks.
It also disables Address Translation Services (ATS) wherever supported in the managed hierarchy so translated requests cannot bypass SMMU Stage-2 translation~\cite{pcie-ats-spec, ArmSpecSMMU}.
On subsequent updates, the engine rejects writes that weaken the required ACS controls or enable ATS\@.
The engine admits an upstream bridge or host controller update only if every affected CPU physical MMIO window assigned to a Realm continues to reach the same PCIe range on the assigned device and device traffic remains subject to the required SMMU checks.

\subsection{Confining Guest Configuration}

Although guest drivers expect standard PCIe configuration operations, letting a Realm modify physical configuration registers directly would break isolation across devices.
To preserve driver compatibility while confining the guest, \sysname{} provides a restricted configuration view of each assigned device.
The engine exposes virtual BARs (vBARs) so drivers can probe resource sizes and select addresses in their intermediate physical address (IPA) space without changing the assigned physical allocation.
BAR size probes return a mask derived from the physical window's size, while ordinary reads report the guest's current vBAR value.
When a guest programs an address, the engine updates the vBAR state in the device's record and requests a Stage-2 remap of the assigned physical window at the selected IPA\@.
The host relays this request through RMI\@.
For a Stage-2 mapping of an assigned window, the requested physical base and size must match the device's record.
The engine admits the mapping only if the target IPA range also matches the recorded vBAR request and does not conflict with existing mappings in the owning Realm.
The engine rejects guest Resizable BAR (REBAR) updates and validates other guest configuration writes against the recorded allocations and required forwarding and translation controls before execution.

For example, suppose an assigned device's MMIO window begins at PCIe bus address $b$ and CPU physical address $p$, and the guest selects IPA base $g$ via its vBAR.
For an offset $\mathit{off}$ within the window, Stage-2 translation maps a guest access at $g+\mathit{off}$ to $p+\mathit{off}$, which the host bridge translates to $b+\mathit{off}$.
If the guest later selects a different IPA base $g'$, the updated mapping redirects $g'+\mathit{off}$ to the same $p+\mathit{off}$ while keeping the physical BAR and host bridge translation unchanged.

\subsection{Committing Validated Updates Atomically}

Concurrent updates to different devices can affect the same isolation constraints, so competing updates must not interleave between validation and commit.
We therefore perform isolation validation, transaction submission, and any corresponding update to the device records as one atomic commit.

On PCIe controllers that multiplex multiple devices behind a shared target selector and data window, separating target selection from the register access across trust boundaries would allow a competing request to change the selected device before the validated access completes.
\sysname{} therefore controls the entire interface within the RMM and serializes target selection with the validated access to prevent time-of-check to time-of-use (TOCTOU) races.

To support diverse controllers, we separate isolation enforcement from access sequences through a minimal platform transaction executor.
Each executor issues accepted accesses for its controller, so platforms using the Enhanced Configuration Access Mechanism (ECAM) or shared data windows reuse the same ownership and isolation checks.

\section{Implementation}

We implement \sysname{} with a complete Android environment in a Realm and enforce its isolation in trusted firmware.
The QEMU prototype validates isolation mechanisms, while the Raspberry Pi 5 prototype evaluates end-to-end functionality and performance.

\subsection{CCA and Android Stack}

The Root world firmware uses Trusted Firmware-A (TF-A) LTS v2.14.1~\cite{TrustedFirmwareA_lts_v2_14_1}, and the RMM uses TF-RMM v0.7.0~\cite{TFRMM_v0_7_0}.
The Realm guest uses an Android kernel based on Linux 6.12 r30~\cite{android-kernel-source}.
We port Arm's public Linux CCA guest patches~\cite{linux-cca} to this Android kernel so that it can use Realm memory and issue Realm Services Interface (RSI) calls.
The ported \texttt{arm-cca-guest} driver exposes attestation reports to user space through \texttt{configfs}.

Android user space is built from AOSP Android 15 r36~\cite{aosp-source}.
We define a Realm Android build target that adapts board configuration and boot properties to start Android platform services inside the Realm.
The target selects the required packages and configures SELinux permissions for these services.
The resulting initramfs serves as the Android root filesystem and includes the contents of the build's immutable partitions, such as \texttt{system} and \texttt{vendor}.
The Linux 6.12 Android kernel and this initramfs form the boot payload covered by the initial Realm measurement.
Android then manages platform services and the local GUI agent through its standard lifecycle.

\subsection{Device Assignment and Graphics}

We extend the Arm Linux CCA host kernel~\cite{linux-cca} with PCIe device assignment support and port the extensions to the Raspberry Pi 5 Normal world host kernel (\texttt{rpi-6.18.y})~\cite{raspberrypi_linux}.
In the host user space, we use the Linaro QEMU virtual machine monitor (VMM)~\cite{linaro-qemu} to launch Realm VMs under KVM and add a virtual \texttt{assign-pci} device in this VMM to forward device assignment requests to the host kernel.

On the Raspberry Pi 5 prototype, this mechanism assigns a discrete AMD Radeon RX 460 GPU and a PCIe USB controller exclusively to the Realm.
Both devices remain assigned throughout the Realm's lifetime.
The Radeon GPU drives an external monitor over HDMI, while the assigned USB controller connects the touchscreen, Wi-Fi adapter, microphone, and removable storage directly to guest drivers inside the Realm.
The local GUI agent communicates with the trusted server through this Wi-Fi adapter.

In Android user space, we adapt \texttt{gralloc}, Mesa 3D 25.1.4~\cite{mesa3d}, and the hardware composer to render and composite surfaces on the assigned GPU without relying on any Normal world graphics service.
In the guest kernel, we update the \texttt{amdgpu} driver's memory mapping routines to apply the page attributes required inside a Realm.
This graphics stack supports native frame capture inside the Realm via Android's MediaProjection service as well as Vulkan compute execution for on-device AI inference.

\subsection{PCIe Configuration Commit Engine}
\label{sec:impl-commit-engine}

We integrate \sysname{}'s PCIe Configuration Commit Engine into TF-RMM and adapt the host kernel to submit configuration requests through RMI\@.
The engine performs final isolation checks and issues accepted physical configuration accesses through platform executors.

\paragraph{Request mediation}
We extend TF-A to delegate physical PCIe configuration regions and controller registers to Realm PAS, while the engine excludes them from guest mappings.
We add \texttt{RMI\_PCI\_CONFIG\_READ} and \texttt{RMI\_PCI\_CONFIG\_WRITE} for PCIe configuration space accesses, and \texttt{RMI\_PCI\_RC\_READ} and \texttt{RMI\_PCI\_RC\_WRITE} for root complex and controller register accesses.
The host kernel invokes these commands instead of mapping physical ECAM or controller regions.
Guest access to emulated configuration windows traps into TF-RMM through Stage-2 translation aborts.
The engine checks every endpoint configuration request for device ownership before applying policy.

\paragraph{Physical configuration checks}
The engine tracks ownership at endpoint device granularity and records the device's MMIO resources upon assignment.
It applies platform address translation rules to convert between PCIe bus addresses in hardware BARs and CPU physical addresses in Stage-2 mappings.
We implement the physical MMIO range tracker as an array sorted by start address and test adjacent entries when inserting a range.
The configuration handlers consult this tracker when processing BAR writes and requests to enable memory decoding.
When a host enable request would activate a conflicting staged BAR, our prototype handler writes zero to the offending BAR before enabling memory decoding so the conflicting range cannot take effect.
Our capability checks in the request handlers reject REBAR resizing for assigned devices and writes that weaken ACS or enable ATS\@.

\paragraph{Guest configuration}
Our vBAR layer supports standard resource discovery and address selection for 32-bit and 64-bit MMIO BARs, including prefetchable windows.
At assignment, the vBAR layer obtains each MMIO BAR's size through a physical probe and restores its original value.
It caches the resulting size mask and returns it for guest size probes.
Guest address writes update vBAR state and generate Stage-2 mapping requests.
Host KVM relays these requests through RMI, and the physical BARs remain fixed.

\paragraph{Transaction submission}
We implement platform executors to issue physical configuration accesses accepted by the engine.
The ECAM executor addresses each device directly, while the Raspberry Pi 5 executor selects a target device before accessing a shared data window.
Within TF-RMM, a single controller lock serializes host and Realm requests so target selection and data access execute in one critical section.
Memory barriers preserve controller ordering.

\subsection{GUI Agent and Trusted Server}

\paragraph{Local agent}

We implement the local GUI agent as an Android service inside the Realm that accepts text requests or locally recognized speech.
For on-device speech recognition, the agent runs the \texttt{parakeet-tdt-0.6b-v2} model~\cite{nvidia2025parakeet} on the assigned GPU through MNN 3.4.1's Vulkan backend~\cite{alibaba2020mnn,mnn_v3_4_1}.
Speech recognition runs alongside application rendering, keeping the target interface visible and interactive.
Either direct text input or the recognized speech text supplies the initial task request to the trusted server.

At each automation step, the agent captures the screen via MediaProjection, sends it to the trusted server for inference, and executes each returned JSON action, such as a click or text entry, through Android's Accessibility service.
This interaction loop repeats until the server returns a terminal status.

\paragraph{Server reasoning}

Upon receiving the initial task request, the trusted server invokes Qwen3-4B~\cite{qwen3technicalreport} to query a retrieval-augmented generation (RAG) service for enterprise records relevant to the task and assemble structured task context.
At each interaction step, AgentCPM-GUI~\cite{zhang-etal-2025-agentcpm} takes this task context together with the latest screenshot and outputs the next structured GUI action.
Task communication between the local GUI agent and the trusted server uses gRPC.

\begin{figure}[t]
    \centering
    \includegraphics[width=\linewidth]{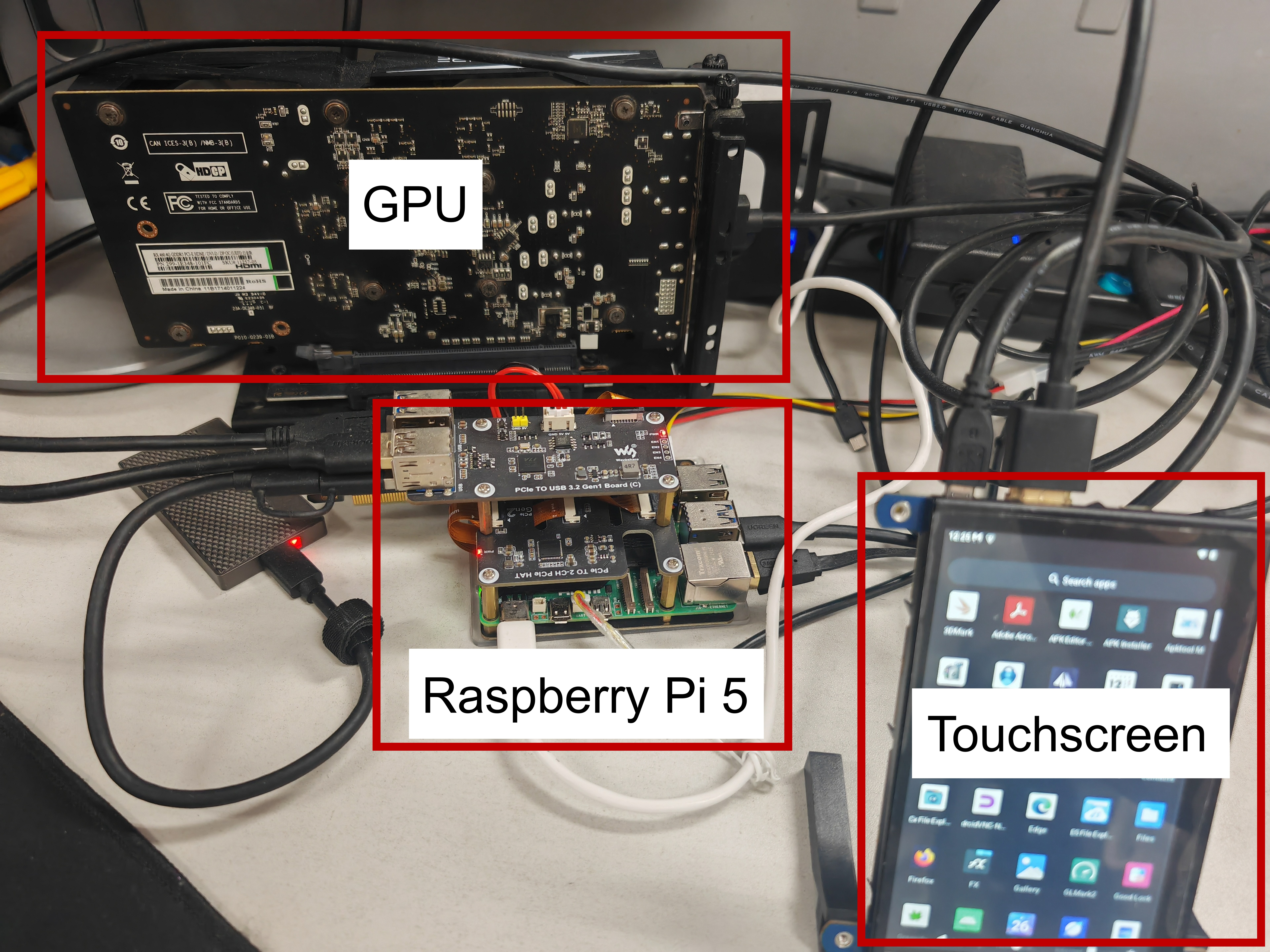}
    \caption{Physical performance prototype of \sysname{} with the Raspberry Pi 5, assigned GPU, USB controller, and touchscreen display.}
    \label{fig:v3-platform}
\end{figure}

\subsection{Prototype Platforms}
\label{sec:prototype-impl}

Our security prototype uses QEMU v10.2.0~\cite{qemu_project_qemu} to emulate Arm CCA\@.
Our performance prototype runs on a Raspberry Pi 5 equipped with a Broadcom BCM2712 SoC (four Cortex-A76 cores) and 16~GB of DRAM, allocating three virtual CPUs and 8~GB of memory to the Realm.
As shown in Figure~\ref{fig:v3-platform}, a two-port PCIe expansion board (HAT) attaches both the discrete AMD GPU and the PCIe USB controller assigned to the Realm, paired with a $480\times800$ touchscreen operating at 60~Hz.

We port the CCA firmware to the Raspberry Pi 5 to run the full system and approximate CCA runtime overhead on Armv8 hardware.
Specifically, we extend the TF-A memory layout for the RMM and Granule Protection Table, and add an EL3 compatibility layer that emulates the expected CCA register state and maps CCA cache operations to Armv8 sequences.
Within TF-RMM, we provide software alternatives for CCA architectural features and port interrupt handling to GICv2.

\section{Security Analysis}

We analyze how \sysname{} protects the confidentiality and integrity of application state and GUI interaction against adversaries in Section~\ref{sec:threat-model}.
Table~\ref{tab:v3-security-map} maps attacks by a compromised host and malicious Realms to \sysname{}'s defenses.

\begin{table}[t]
    \centering
    \caption{Host and malicious Realm attacks addressed by \sysname{}.}
    \label{tab:v3-security-map}
    \begin{tabular}{@{}p{0.71\columnwidth}c@{}}
        \toprule
        Attack                                                & Defenses       \\
        \midrule
        Application state access in Realm memory              & D1, D3, D5     \\
        GUI observation disclosure, substitution, or replay   & D1, D3, D4, D5 \\
        GUI action disclosure, modification, or replay        & D1, D4         \\
        User feedback or corrective input manipulation        & D1, D3, D5     \\
        Unauthorized access to assigned devices or their data & D1, D3, D5     \\
        Overlapping MMIO ranges or bypassed SMMU checks       & D1, D3, D5     \\
        Unauthorized physical PCIe configuration access       & D1, D3, D5     \\
        Guest kernel, Android image, or package substitution  & D2             \\
        Stale CCA evidence reuse                              & D2, D4         \\
        GUI agent session or server impersonation             & D2, D4         \\
        \bottomrule
    \end{tabular}
    \par\medskip
    \begin{minipage}{0.94\columnwidth}
        \raggedright
        \textbf{D1}: GPC and RMM Stage-2 isolation; \textbf{D2}: attestation and software admission; \textbf{D3}: device access and interrupt protection; \textbf{D4}: secure channel; \textbf{D5}: device isolation across shared PCIe hierarchies.
    \end{minipage}
\end{table}

\subsection{Protected Execution and Communication}

A compromised Normal world host may attempt to inspect or alter application state and GUI data by mapping memory assigned to the protected Realm.
The GPC rejects Normal world accesses to Realm PAS memory, while RMM Stage-2 translation prevents malicious Realms from mapping the protected Realm's memory~\cite{ArmLearnArchitectureCCA, ArmSpecRME}.
These restrictions keep application runtime state and GUI data inaccessible to the adversary.
Observations rendered and captured within the Realm therefore remain confidential and intact in memory, and pending GUI actions stay protected until Android executes them.
For remote inference, the secure channel protects messages exchanged with the trusted server against disclosure, modification, and replay.

Replacing software covered by the initial Realm measurement changes the measured state, causing the trusted server to reject the session.
Runtime verification and admission under the provisioning policy anchored in the measured Android image prevent substitution of an unapproved agent or target application outside the initial payload.
Fresh CCA evidence bound to the secure channel prevents stale evidence from authenticating a different session.
The agent credential presented over this channel prevents impersonation of the authorized agent, while channel authentication prevents server impersonation.

\subsection{Protected Physical Interaction}

A compromised host or malicious Realm may try to inspect or modify GUI interaction through the assigned devices.
The GPC and RMM Stage-2 mappings deny the adversary access to assigned MMIO windows, protecting the GPU state used to display the application's interface~\cite{sridhara2024acai, sang2025portal}.
The SMMU rejects DMA from the adversary's devices to the protected Realm's memory using the permissions associated with their unforgeable transaction identities~\cite{sridhara2024acai, ArmSpecSMMU}.
Trusted firmware control of these permissions prevents the host from granting its devices access to that memory.

Attempts to capture spoken commands or inject synthetic touch events fail because exclusive assignment denies the adversary access to the input controller and its DMA buffers.
Realm memory isolation protects input after delivery, while interrupt protection preserves the integrity of device events delivered to the Realm~\cite{bertschi2027devloredeviceinterruptprotection}.
These protections ensure the confidentiality and integrity of user input from capture through processing in the Realm.

\subsection{Device Isolation on Shared PCIe Hierarchies}
\label{sec:security-pcie}

An adversary can attempt to reach an assigned device's data indirectly by changing another device's address decoding or transaction routing.
For example, a conflicting decoder can claim accesses intended for the GPU's MMIO window, potentially exposing GUI data sent to that window~\cite{Zhou/SP.2012.42}.
Interference with GPU data or display state can then corrupt agent observations or mislead the user.

The ownership check rejects direct changes to the victim's configuration, while the isolation check uses the victim's device record to prevent another device from activating an overlapping range.
While decoding is active, splitting a BAR update into multiple writes cannot create a transient overlap because each intermediate value is checked before taking effect.
Activating a conflicting BAR staged on an inactive attacker device also fails because the engine checks staged windows before enabling decoding.

Guest address writes select only the window's IPA, and the engine rejects requests to resize the physical window.
A malicious Realm therefore cannot move or enlarge that window to overlap another device's resources.
The host cannot substitute a different physical window or guest address in a relayed remap because the engine checks the requested physical range against the device's record and the target IPA against the recorded vBAR request (Section~\ref{sec:design-pcie}).

The engine rejects upstream bridge or controller updates that change the device or PCIe bus address reached by an assigned CPU physical MMIO address, or that let device traffic bypass SMMU checks.
The adversary therefore cannot redirect an authorized access by changing upstream translation or routing.
Attempts to send peer transactions directly to an assigned device fail because the enforced forwarding controls direct this traffic upstream through the SMMU, which checks the originating device's permissions.
Attempts to enable ATS also fail the translation policy check, so the adversary cannot use translated requests to bypass SMMU Stage-2 enforcement.

The GPC, RMM Stage-2, and SMMU Stage-2 restrictions on physical configuration interfaces prevent the adversary from bypassing the engine through direct CPU or DMA access.
The atomic commit also prevents competing requests from switching a shared controller's target or invalidating an isolation check before the validated access takes effect.
By preserving disjoint decoding and the required forwarding and translation controls throughout assignment, these checks maintain exclusive access to the assigned devices.
Together with Realm memory isolation and authenticated communication, this device isolation protects the complete GUI interaction on which agent execution and user review depend.

\section{Evaluation}

We evaluate \sysname{}'s protection mechanisms and its support for GUI automation through existing applications.

\subsection{Experimental Setup}

We use the QEMU prototype of \sysname{} for security validation and its Raspberry Pi 5 prototype for end-to-end functionality and performance evaluation.
The security prototype runs on a server with a 32-core AMD EPYC 9374F CPU and 192~GB of RAM\@.
The performance prototype uses the hardware and PCIe peripherals described in Section~\ref{sec:prototype-impl} and shown in Figure~\ref{fig:v3-platform}.

On the Raspberry Pi 5, we compare \sysname{} with \emph{Native Android}, a baseline that boots the same AOSP Android 15 image and Linux 6.12 Android kernel directly on the host.
Both configurations use identical workloads, CPU frequency, and physical GPU and USB peripherals.
We take one Cortex-A76 core offline in Native Android so that both environments run on three CPU cores.
\sysname{} runs its full CCA firmware with the commit engine throughout all Raspberry Pi 5 evaluations to include the resulting software overhead.

The trusted server runs on a machine with two 16-core Intel Xeon Gold 6426Y CPUs, 256~GB of RAM, and two NVIDIA RTX 4090 GPUs, hosting both the enterprise application backends and the GUI agent reasoning models.

\subsection{Security Validation}

\subsubsection{Trusted firmware additions}

Measured with \texttt{cloc}~\cite{cloc}, the PCIe configuration enforcement adds 48 lines to TF-A and 1,377 to TF-RMM, totaling 1,425 lines of trusted firmware.

\subsubsection{CCA isolation and measurement}
\label{sec:eval-cca-sec}

Using the QEMU security prototype, we verify the Arm CCA attestation and hardware isolation primitives used by \sysname{}.
We boot the protected Realm from a measured payload consisting of the Linux 6.12 guest kernel and an initramfs containing the immutable Android partitions.
From Android user space, we submit a fresh challenge through \texttt{configfs} to obtain the Realm's attestation report.
When we boot the Realm with a modified payload, the initial Realm measurement in the report differs from the value for the original payload.

We then test access to a memory granule delegated to the protected Realm and a PCIe peripheral assigned exclusively to it.
Direct access to the delegated granule from the Normal world raises a Granule Protection Fault (GPF).
For the peripheral, the platform rejects the host's direct access request while the same device remains accessible to its owning Realm.

\subsubsection{PCIe device isolation}
\label{sec:eval-pcie}

\paragraph{Configuration interface confinement}

We verify in the QEMU prototype that the Normal world host cannot bypass the commit engine by directly accessing the physical PCIe configuration space.
Direct Normal world accesses to the physical ECAM region trigger a hardware GPF\@.

\paragraph{Guest configuration confinement}

TF-RMM logs from the QEMU prototype show that when a guest BAR write traps, the commit engine records the guest's address choice in vBAR state and generates a Stage-2 remapping request while preserving the assigned physical BAR addresses.

\paragraph{Host physical BAR conflicts}

We test whether \sysname{} prevents the host from activating physical address conflicts with an assigned device.
We compare \sysname{} with an ablated build that retains conflict detection and logging in TF-RMM but disables the engine's conflict enforcement.

In QEMU, the victim Realm holds an exclusively assigned \texttt{virtio-blk-pci} device, while the Normal world host controls a \texttt{virtio-rng-pci} device and programs its BAR to overlap the assigned device's physical MMIO window.
For both 32-bit and 64-bit MMIO BARs, the host disables memory decoding on its device, writes the overlapping address, and requests re-enabling decoding.
Under the ablated build, QEMU's physical memory tree shows active overlapping MMIO windows at the assigned device's addresses.
With \sysname{}, the commit engine clears the conflicting BAR before completing the enable request.
QEMU's physical memory tree then shows the assigned device's original MMIO windows with no overlapping decoder at those addresses.
These results confirm that \sysname{} preserves exclusive MMIO access to an assigned device even with a malicious and privileged host.

\subsection{Application and Device Compatibility}
\label{sec:eval-compat}

On the Raspberry Pi 5, \sysname{} assigns the GPU and USB controller to the Realm, while the commit engine mediates PCIe configuration accesses for both devices through the board's shared interface.
Both devices complete Linux and Android driver initialization and support application execution, demonstrating that \sysname{}'s configuration enforcement preserves normal device operation.

We evaluate compatibility using 64 arm64 Android application packages (APKs) obtained from Uptodown~\cite{uptodown}.
These applications span eight categories: messaging, utilities, schedules and calendars, writing and notes, browsers, file management, networks, and security and performance tools.
For each category, we select the eight most downloaded packages that do not depend on Google Mobile Services (GMS)~\cite{gms_overview}.

We install each APK without modification and verify that it launches, renders correctly, responds to touchscreen input, and continues running for at least 15 minutes.
All 64 APKs pass these checks, showing that \sysname{} preserves compatibility with unmodified Android applications.

\begin{figure}[t]
    \centering
    \includegraphics[width=0.98\linewidth]{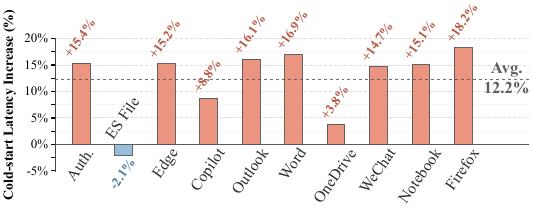}
    \caption{Application cold-start latency in \sysname{} relative to Native Android.
        Auth.\ denotes the authenticator application.}
    \label{fig:v3-cold-start}
\end{figure}

\subsection{Runtime Performance}

\sysname{} runs Android workloads with modest overhead relative to Native Android.

\subsubsection{Application startup}

We measure cold-start latency for ten commonly used applications across authentication, browsing, office work, file management, notes, cloud storage, and messaging.
Before each launch, we force-stop the package, terminate background processes, and wait four seconds.
Android's Activity Manager reports the launch time.
We collect 50 trials per application and configuration.

Figure~\ref{fig:v3-cold-start} reports the results relative to Native Android.
\sysname{} increases cold-start latency by 12.2\% on average, which corresponds to 89.9~ms.
The largest relative increase is 18.2\% for Firefox.
The absolute increase is at most 208.62~ms across all ten applications.

\subsubsection{Graphics}

We run each of the 17 glmark2 scenes~\cite{glmark2} 100 times per configuration.
Mean frame time increases from 9.7938~ms in Native Android to 9.7985~ms in \sysname{}, or 0.05\%.
The largest increase among individual scenes is 0.334~ms, and the overall mean remains below the 16.67~ms budget of the 60~Hz display.
The measurements show that \sysname{} renders through the exclusively assigned GPU with negligible graphics overhead.

\subsubsection{On-device AI inference}
\label{sec:eval-ai}

\begin{figure*}[t]
    \centering
    \includegraphics[width=\textwidth]{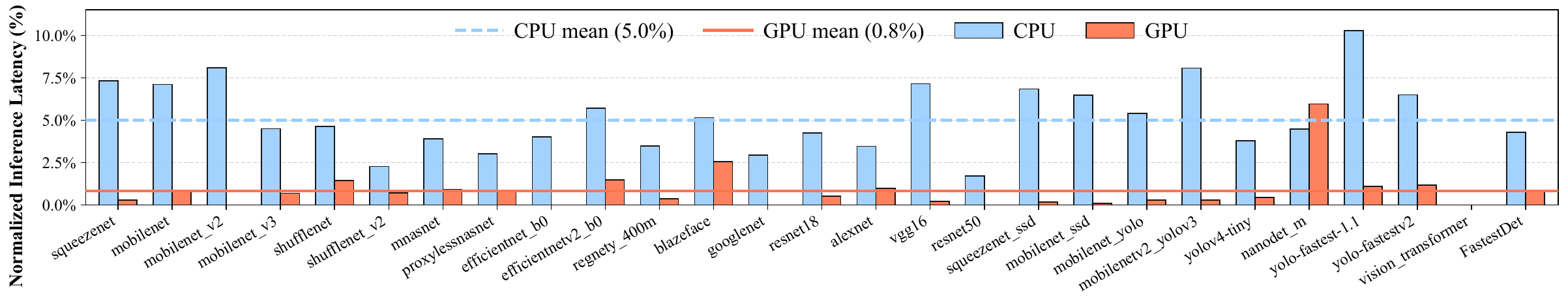}
    \caption{Inference latency overhead of \sysname{} relative to Native Android across 27 NCNN workloads.}
    \label{fig:v3-inference}
\end{figure*}

We measure on-device AI inference overhead in \sysname{} on both the CPU and the exclusively assigned GPU\@.
Using NCNN~\cite{ncnn_20260113} with its Vulkan backend on the GPU, we run 27 workloads and repeat each workload 1,000 times per configuration.
Figure~\ref{fig:v3-inference} reports the percentage increase in latency relative to Native Android.
The average overhead is 5.0\% on the CPU and 0.8\% on the GPU\@.
These measurements show that \sysname{} delivers GPU-accelerated on-device AI inference with performance close to Native Android.

\subsubsection{Configuration mediation}
\label{sec:eval-config-cost}

We instrument TF-RMM on the Raspberry Pi 5 to count mediated PCIe configuration accesses across system boot, application execution, and system shutdown.
During boot and driver initialization, the commit engine processes 465 configuration accesses targeting the GPU and 170 targeting the USB controller.
During application execution, zero configuration accesses target either assigned device; during shutdown, zero accesses target the GPU and two target the USB controller.
The commit engine therefore adds no mediation overhead during application execution, as the Realm accesses both devices directly after initialization.

\subsection{End-to-End GUI Automation}

\subsubsection{Speech-driven interaction}
\label{sec:eval-speech}

On the Raspberry Pi 5 prototype, we run the complete speech-driven GUI automation loop using the assigned GPU and USB controller.
Audio from the USB microphone is transcribed inside the Realm on the GPU\@.
The local agent forwards the recognized request to the trusted server and applies the returned actions until the model returns a terminal status.
The application remains visible and responsive to touchscreen input throughout transcription and automation, so the user can review its state and intervene.

\subsubsection{Enterprise workflow case study}
\label{sec:eval-workflows}

We evaluate three sensitive workflows using unmodified target applications.
\emph{Access delivery} sends temporary test credentials through enterprise email.
\emph{Pricing request} records a price confirmed by the customer in an enterprise quotation system.
\emph{Legacy login} accesses a business application using a password managed by the enterprise and a second authentication factor.

We compare manual execution on Native Android with assisted execution in \sysname{}.
Both conditions use the same application and backend and start from the same application state with corresponding task inputs.

For manual execution, we recruit 15 experienced smartphone users who read the instructions and practice similar tasks with different input values before the measured trials.
Each participant then completes every workflow once, retrieving the required fields from the provided information sources.
For assisted execution, one participant initiates 20 runs per workflow by typing a short request.
The server then prepares workflow context, and the GUI agent operates the application.
In both conditions, a run succeeds only when the application reaches the required final state.
For access delivery, the email must have been sent with the correct information.
For pricing request, the request must contain all required fields.
For legacy login, the application must have logged in to the target account.

We measure completion time from the start of task entry until the application reaches the required final state.
GUI operations are participant screen touches for manual execution and touches during request entry plus subsequent GUI agent actions for assisted execution.
All 15 manual runs for each workflow succeed and are included in the manual means, while assisted completion time is averaged over successful runs.
The assisted GUI operation count is the sum of the mean touches during request entry across all 20 initiated runs and the mean agent actions across successful runs.

Table~\ref{tab:v3-workflows} reports completion time, GUI operations, and assisted success rates.
Among successful runs, assisted execution is 12.77$\times$, 3.38$\times$, and 4.38$\times$ faster across the three workflows.
These speedups reflect the combined benefit of task preparation and GUI automation.
All assisted failures occur when the GUI model incorrectly emits a \texttt{finish} action before the application reaches the required final state.

\begin{table}[t]
    \centering
    \caption{End-to-end enterprise workflow results.
        Time and GUI operations are means.}
    \label{tab:v3-workflows}
    \resizebox{\linewidth}{!}{
        \begin{tabular}{lrrrrr}
            \toprule
                            & \multicolumn{2}{c}{Time (s)} & \multicolumn{2}{c}{GUI operations} & Assisted                      \\
            \cmidrule(lr){2-3}\cmidrule(lr){4-5}
            Workflow        & Manual                       & Assisted                           & Manual   & Assisted & success \\
            \midrule
            Access delivery & 325.55                       & 25.49                              & 337.07   & 52.95    & 75\%    \\
            Pricing request & 109.04                       & 32.26                              & 118.80   & 70.32    & 95\%    \\
            Legacy login    & 73.98                        & 16.90                              & 64.00    & 37.50    & 100\%   \\
            \bottomrule
        \end{tabular}
    }
\end{table}

\section{Discussion and Limitations}

\paragraph{Evaluation platforms}
Since commercial CCA hardware was unavailable, we use QEMU to validate security enforcement and a Raspberry Pi 5 to run \sysname{} on physical devices and measure its runtime overhead.
CAGE~\cite{wang2024cage} and PORTAL~\cite{sang2025portal} likewise separate functional validation from performance measurement.
The Raspberry Pi 5 lacks hardware GPC enforcement, and its tested PCIe devices operate without SMMU enforcement.
The performance measurements therefore exclude these hardware enforcement costs.
Mobile deployment requires Arm CCA hardware with active GPC protection for Realm memory and assigned MMIO windows, together with SMMU Stage-2 enforcement for device DMA\@.

\paragraph{Secure channel}
\sysname{}'s design uses existing attested TLS mechanisms to establish a secure channel bound to verified CCA evidence~\cite{weinhold2025separate}.
Our prototype implements gRPC messaging and CCA attestation report generation.
The gRPC messages can run over this channel without changing the protected GUI interaction logic.

\section{Related Work}

\subsection{Agent Security}

AgenTEE~\cite{abdollahi2026agentee} protects agent execution and third-party services in independently attested CCA Realms while leaving user interaction in the Normal world.
Lu et al.~\cite{lu2026hostabuse} protect authorization decisions for sensitive agent operations using a trusted execution environment (TEE).
CAPED~\cite{shen2026caped} and PrivAuto~\cite{hu2026privauto} locally filter sensitive GUI data sent to remote models.
In contrast, \sysname{} protects complete GUI interaction against a compromised host.

\subsection{Confidential Computing on Mobile Platforms}

The Android Virtualization Framework (AVF)~\cite{android-avf} uses pKVM to protect VMs against a compromised host OS while trusting the hypervisor.
Building on protected VMs, AnBridge~\cite{farina2026anbridge} and AISeal~\cite{android2026aiseal} isolate on-device AI processing.
Aster~\cite{kuhne2026aster} and Islet~\cite{islet2026androidcc} use Arm CCA to protect selected Android workloads from the host hypervisor.
\sysname{} instead protects the complete Android GUI environment and its assigned peripherals from both the host OS and hypervisor, covering the dependencies of unmodified applications.

vTrust~\cite{tang2022vtrust} trusts a remote server to run applications and a local hypervisor to protect I/O.
TinMan~\cite{xia2015tinman} offloads sensitive computation to a trusted node.
\sysname{} retains protected GUI execution and direct device access locally, while model inference can run inside the Realm or at a trusted server.

\subsection{Secure Device Access for Confidential VMs}

CAGE~\cite{wang2024cage} and PORTAL~\cite{sang2025portal} extend Arm CCA protection to integrated devices, while Devlore~\cite{bertschi2027devloredeviceinterruptprotection} protects device interrupt delivery to confidential VMs.
\sysname{} builds on these protections to connect assigned peripherals directly to its protected Realm for user interaction and local execution.

ACAI~\cite{sridhara2024acai} assigns PCIe accelerators exclusively to Realms and protects their memory accesses through trusted address translation and CCA memory isolation.
We identify an isolation gap in its device assignment that allows operations elsewhere in the shared PCIe hierarchy to undermine an assigned device's exclusive access.
\sysname{} closes this gap by checking the effects of configuration operations across devices to preserve exclusive device access.

Arm Realm Management Extension Device Assignment (RME-DA)~\cite{ArmLearnArchitectureCCA} relies on PCIe device security extensions such as the TEE Device Interface Security Protocol (TDISP)~\cite{pcie-ide-tdisp}.
CoDA~\cite{huawei2025hcist} supports peripherals without TDISP through a dedicated Kunpeng PCI Protection Control (PCIPC) hardware module.
\sysname{} isolates conventional PCIe peripherals in trusted firmware through existing configuration interfaces.

\section{Conclusion}

\sysname{} protects complete mobile GUI interaction while keeping applications visible and interactive for user review and correction during automation.
Its protection boundary covers the full Android GUI environment and its assigned integrated or PCIe devices, as required by application dependencies and direct user interaction.
\sysname{} maintains this boundary on shared PCIe hierarchies by ensuring exclusive access to assigned devices while other owners operate their peripherals.
Its configuration enforcement retains standard guest driver operations while keeping the enforcement TCB small.

Security analysis establishes confidentiality and integrity guarantees for \sysname{} against a compromised host and malicious Realms.
Experiments demonstrate that \sysname{} enforces device isolation, preserves compatibility with unmodified applications, and delivers GPU rendering and on-device AI inference at modest runtime cost.
Enterprise workflow case studies show that \sysname{} automates tasks through existing graphical interfaces and backends.

\bibliographystyle{IEEEtran}
\bibliography{
    references/ieeetran_control,
    references/architecture_specs,
    references/impl_resources,
    references/confidential_computing,
    references/trusted_io_accelerators,
    references/mobile_systems_security,
    references/gui_agents_security,
    references/evaluation_resources
}

\end{document}